\documentclass[aps,pra,twocolumn,superscriptaddress,nofootinbib,longbibliography]{revtex4-2}

\usepackage{graphicx}
\usepackage{amsmath,amssymb,amsthm}
\usepackage{bm}
\usepackage{braket}
\usepackage{booktabs}
\usepackage{multirow}
\usepackage{float}
\usepackage{algorithm}
\usepackage{algpseudocode}
\usepackage[colorlinks=true,linkcolor=blue,citecolor=blue,urlcolor=blue]{hyperref}

\newtheorem{theorem}{Theorem}

\begin{document}

\title{Two-Stage Quantum-Walk Algorithm for Constrained Combinatorial Optimization: Protein Folding on a Tetrahedral Lattice}

\author{Kang Xu}
\thanks{These authors contributed equally to this work.}
\affiliation{Centre for Quantum Information, Simulation and Algorithms, The University of Western Australia, Perth, Australia}
\affiliation{University Paris City \& University of Reunion, France}

\author{Mathieu Roget}
\thanks{These authors contributed equally to this work.}
\affiliation{Centre for Quantum Information, Simulation and Algorithms, The University of Western Australia, Perth, Australia}
\affiliation{University Paris City \& University of Reunion, France}

\author{Kaushika De Silva}
\affiliation{Centre for Quantum Information, Simulation and Algorithms, The University of Western Australia, Perth, Australia}
\affiliation{University Paris City \& University of Reunion, France}

\author{C\'edric Damour}
\affiliation{ENERGYLab, University of Reunion, Saint Denis, France}

\author{Yusen Wu}
\affiliation{Centre for Quantum Information, Simulation and Algorithms, The University of Western Australia, Perth, Australia}

\author{Frederic Cadet}
\thanks{jingbo.wang@uwa.edu.au\\frederic.cadet.run@gmail.com}
\affiliation{University Paris City \& University of Reunion, France}
\affiliation{PEACCEL, Quantum for Biologics, Paris, France}

\author{Jingbo B. Wang}
\thanks{jingbo.wang@uwa.edu.au\\frederic.cadet.run@gmail.com}
\affiliation{Centre for Quantum Information, Simulation and Algorithms, The University of Western Australia, Perth, Australia}
\affiliation{Quantum Computing Solutions, QTensor Pty Ltd, Perth, WA, Australia}

\begin{abstract}
The exponential growth of the conformational search space makes protein structure prediction a promising candidate for quantum advantage. However, quantum optimisation of lattice protein models faces two challenges: (1) the fraction of self-avoiding conformations shrinks rapidly with chain length, falling below 5\% at 13 residues on the tetrahedral lattice, and (2) standard mixing operators ignore the self-avoidance constraint, therefore spreading probability across infeasible conformations. We propose a novel anchored quantum walk optimisation algorithm (AQWOA), a two-stage framework that separates feasible-state preparation from energy optimisation. In the first stage, the original quantum walk optimisation algorithm (QWOA) prepares a sequence-independent anchor state concentrated on self-avoiding conformations, reaching total feasible probabilities of at least 98.8\% for chains of 5--13 residues. In the second stage, this anchor state serves both as a warm start and as the basis of a novel anchor mixer that keeps the search largely within the feasible subspace. Across 300 sequences of 6--11 residues, AQWOA keeps the mean feasible probability above 91\% and, at 11 residues, raises the mean ground-state probability from 0.02\% to 17.5\% relative to standard QWOA, a gain that neither component achieves alone. AQWOA provides a general framework for quantum optimisation of constrained combinatorial problems.
\end{abstract}


\maketitle

\section{Introduction}
Protein structure prediction (PSP) aims to infer the three-dimensional conformation of a protein from its amino acid sequence, providing a structural basis for understanding protein function, disease-related mutations, and drug design.
Despite its fundamental importance, PSP remains a challenging task due to the enormous conformational search space, which grows rapidly with protein chain length. This challenge is further compounded by the complex and rugged energy landscape governing protein folding, where the native conformation emerges from the interplay of local interactions, long-range contacts, solvent effects, and conformational dynamics. Traditional physics-based approaches, such as molecular dynamics (MD) simulations \cite{shaw2010atomic}, are computationally expensive, particularly when exploring complex protein energy landscapes. Meanwhile, deep learning methods, notably AlphaFold2 \cite{jumper2021highlyAF2} and AlphaFold3 \cite{abramson2024accurateAF3}, have achieved remarkable predictive accuracy but remain dependent on training data and may face challenges in modeling highly flexible structures. These limitations motivate the exploration of quantum algorithms for protein folding problems\cite{doga2024perspective,selvaraj2026exploring}. 

Due to its ability to exploit quantum superposition and interference to explore large conformational spaces, quantum computing has emerged as a promising approach to protein structure prediction by formulating protein folding as an energy minimization problem. Most existing quantum approaches \cite{linn2025efficient,zhang2025qdockbank,romero2025protein,irback2022folding,gellersen2026penalty,pamidimukkala2024protein,chandarana2023digitized,wang2025efficient} employ lattice models to discretize the continuous conformational space, thereby transforming protein folding into a combinatorial optimization problem amenable to quantum algorithms. Early work by Perdomo-Ortiz et al. \cite{perdomo2012finding} formulated lattice protein folding as a quadratic unconstrained binary optimization (QUBO) problem and demonstrated its implementation using quantum annealing, although the reduction to quadratic interactions required additional ancillary qubits. Subsequently, Fingerhuth et al. \cite{fingerhuth2018quantum} introduced a one-hot encoding scheme and investigated constraint-aware QAOA mixers~\cite{farhi2014quantum,hadfield2019quantum,bartschi2020grover} to improve the exploration of valid conformations, at the expense of increased qubit requirements compared with more compact binary encodings. To improve quantum resource efficiency, Robert et al. \cite{robert2021resource} introduced a tetrahedral lattice formulation with compact turn encoding, requiring only $\mathcal{O}(N^2)$ qubits for a peptide of length $N$, and demonstrated its applicability to small peptide models using CVaR-VQE combined with evolutionary optimization.

While significant progress has been made, efficiently identifying low-energy, geometrically feasible conformations remains a significant challenge. In 2023, Boulebnane et al. \cite{boulebnane2023peptide} demonstrated that QAOA could effectively generate self-avoiding walks (SAWs), but its performance deteriorated substantially when peptide interaction energies were incorporated, highlighting the difficulty of optimizing energy while maintaining conformational feasibility. Beyond optimization performance, Linn et al. \cite{linn2024resource} identified quantum gate complexity as a major scalability bottleneck for lattice-based protein folding. Roget et al. \cite{roget2026assessing} further revealed a clear correlation between contact-based Hamiltonian energies and structural similarity to native conformations, particularly for longer proteins, supporting the use of energy-based formulations for protein structure prediction. Bias-field digitized counterdiabatic quantum optimization (BF-DCQO) \cite{romero2025bias} was subsequently applied to tetrahedral lattice protein folding on trapped-ion quantum hardware, using up to 61 qubits of a 64-qubit device \cite{gomez2026protein}. Although this work demonstrated progress toward larger-scale quantum protein folding, the raw quantum samples still contained constraint-violating conformations, and obtaining lowest-energy conformations relied on consensus-based post-processing and geometric filtering.

\begin{figure*}[!t]
\centering
\includegraphics[width=\textwidth]{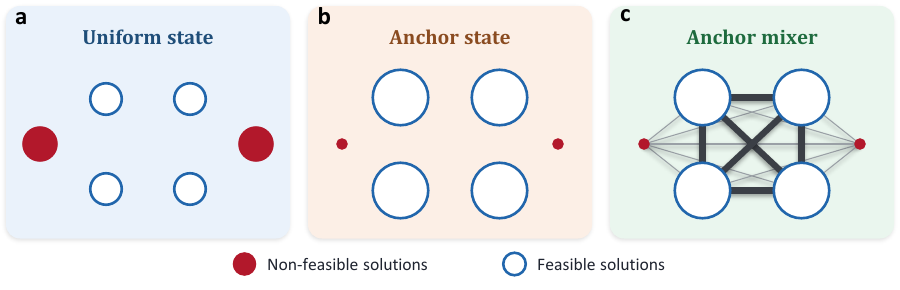}

\caption{From the uniform state to the anchor state and anchor mixer. Open circles denote feasible solutions and filled circles denote infeasible ones; circle size indicates probability amplitude. (a)~The uniform state assigns the same amplitude to every solution. (b)~The anchor state $\ket{r}$ prepared in Stage~I concentrates its amplitude on feasible solutions. (c)~The anchor mixer $e^{-it\ket{r}\!\bra{r}}$ is a quantum walk on the graph with adjacency matrix $\ket{r}\!\bra{r}$: thick edges connect feasible solutions to each other, and thin edges connect them to infeasible ones.}
\label{fig:motivation}
\end{figure*}

These papers highlight two fundamental challenges in quantum protein folding: first, efficiently preparing quantum states with high probabilities of geometrically feasible conformations; and second, effectively identifying low-energy structures within the feasible conformational space. To address these challenges, we propose a two-stage quantum walk optimization framework that separates geometric feasibility from conformational energy minimization, aiming to reduce the difficulty of searching for low-energy structures in a conformational space dominated by geometrically infeasible configurations. Both stages build on the quantum walk optimization algorithm (QWOA)~\cite{marsh2019quantum,marsh2020combinatorial}, which generalizes QAOA by implementing the mixing operator as a continuous-time quantum walk, so that the mixer can be tailored to the problem structure. Its non-variational variant (NVQWOA)~\cite{bennett2024non} generates all layer angles from three global parameters, independently of the circuit depth. In the first stage, we equip the NVQWOA with a heuristic initialization strategy to tackle the SAW problem and prepare the anchor state, which places a high probability on feasible conformations. In the second stage, this state is used both as a warm start for subsequent QWOA layers and to construct the anchor mixer, which guides the subsequent optimization of protein interaction energies toward geometrically feasible, low-energy conformations. This is achieved by using a quantum walk over a complete graph weighted by the amplitudes of the anchor state as the anchor mixer. Both the anchor state and the anchor mixer are illustrated in Fig.~\ref{fig:motivation}. We refer to the resulting algorithm as Anchored QWOA (AQWOA). This algorithm is summarized in Fig.~\ref{fig:overview}. Our numerical results show that the favorable start allows Stage~I to prepare an anchor state with a feasible probability of at least $98.8\%$ for $N=5$--$13$ at $p_1=20$, whereas random initialization mostly remains near the uniform-state level for longer chains. In Stage~II, AQWOA keeps the mean feasible probability above $91\%$ for $N=6$--$11$, compared with at most $54\%$ for the standard QWOA, and at $N=11$ raises the mean ground-state probability by nearly three orders of magnitude, from $0.02\%$ to $17.5\%$.

This work makes the following key contributions:
\begin{enumerate}
\item \textbf{Two-stage optimization framework.} We propose a two-stage quantum walk optimization framework that separates geometric feasibility from conformational energy minimization, reducing the difficulty of searching for low-energy structures in a conformational space dominated by geometrically infeasible configurations.
\item \textbf{Anchor state and anchor mixer.} We develop the two key components of the framework: the anchor state, prepared by NVQWOA with a heuristic favorable start derived from a landscape analysis, and the anchor mixer, which is built from the anchor state and limits the leakage into infeasible conformations. 
\item \textbf{Numerical performance evaluation.} Through exact statevector simulations of lattice protein-folding instances, the proposed framework is shown to maintain a high probability of geometrically feasible conformations while substantially improving the ground-state probability over original initialization and mixer strategies.
\end{enumerate}

The remainder of this paper is organized as follows. Section \ref{sec:background} introduces the problem formulation and the relevant quantum optimization methods. Section \ref{sec:framework} presents the proposed two-stage framework. Section \ref{sec:results} describes the numerical experiments and discusses the results. Finally, Section \ref{sec:conclusion} concludes the paper.

\section{Background}
\label{sec:background}
This section introduces the protein folding problem on a tetrahedral lattice and outlines the fundamental principles of the quantum algorithms employed in the two stages of the proposed framework.

\subsection{Tetrahedral lattice protein model}
\label{sec:encoding}
We follow the tetrahedral lattice and turn encoding of Robert et al.~\cite{robert2021resource} but omit their interaction register, so the problem is defined on the configuration register alone. A protein of $N$ residues is represented by $N$ beads connected by $N-1$ bonds, and bond $k$ takes one of four directions $a_k\in\{0,1,2,3\}$, encoded by two qubits. As the two sublattices of the tetrahedral lattice alternate along the chain, the same label corresponds to opposite displacements on consecutive bonds. For residues $i<j$, the net number of steps along direction $a$ is $\Delta n_a(i,j)=\sum_{k=i}^{j-1}(-1)^k\,\mathbb{I}[a_k=a]$, and their squared lattice distance is
\begin{equation}
d(i,j)=\sum_{a=0}^{3}\left[\Delta n_a(i,j)\right]^2,
\label{eq:distance}
\end{equation}
where $d(i,j)=0$ means that the two residues occupy the same site and $d(i,j)=1$ means that they are nearest neighbours. Fixing the first two turns removes the rotational symmetry and leaves a turn string $x$ of $N-3$ free turns on $n_t=2(N-3)$ qubits.

\subsection{Self-avoiding walk and protein structure prediction problem}
\label{sec:saw}

The self-avoiding walk (SAW) problem keeps only the geometric constraint of folding: no two beads may occupy the same lattice site. The SAW cost operator counts the overlapping residue pairs:
\begin{equation}
Q_{\mathrm{SAW}}=\sum_x C_{\mathrm{SAW}}(x)\ket{x}\!\bra{x}
\qquad
\label{eq:hsaw}
\end{equation}
where $C_{\mathrm{SAW}}(x)=\sum_{1\le i<j\le N}\mathbb{I}[d(i,j)=0]$ is the number of overlapping residue pairs in $x$. A conformation is feasible if it contains no overlaps, and $\mathcal{F}=\{x:C_{\mathrm{SAW}}(x)=0\}$ denotes the set of feasible conformations. Throughout this work, feasibility refers exclusively to self-avoidance on the tetrahedral lattice and does not imply full stereochemical or thermodynamic plausibility.

Protein structure prediction adds the residue--residue interaction energy to the SAW constraint. Non-bonded contacts are possible only for pairs in
\(\mathcal{C}=\{(i,j):1\le i<j\le N,\ j\ge i+5,\ j-i\ \mathrm{odd}\}\),
and such a pair contributes the Miyazawa--Jernigan energy $\epsilon_{ij}<0$~\cite{miyazawa1996residue} when its residues are nearest neighbours. The PSP cost operator is
\begin{equation}
Q_{\mathrm{PSP}}=Q_{\mathrm{MJ}}+\lambda_N Q_{\mathrm{SAW}},
\label{eq:hpsp}
\end{equation}
where $Q_{\mathrm{MJ}}=\sum_x\sum_{(i,j)\in\mathcal{C}}\epsilon_{ij}\,\mathbb{I}[d(i,j)=1]\ket{x}\!\bra{x}$ is the interaction energy. The penalty weight $\lambda_N$ depends only on the chain length and must be sufficiently large; we choose it such that, for every sequence, the ground states of $Q_{\mathrm{PSP}}$ are exactly the minimum-energy self-avoiding conformations $X^{*}=\arg\min_{x\in\mathcal{F}}Q_{\mathrm{MJ}}(x)$. Both cost operators are diagonal, so each cost layer only imprints an $x$-dependent phase.

\subsection{Quantum walk optimization algorithms}
The quantum walk optimization algorithm (QWOA) alternates a
cost-dependent phase evolution with a continuous-time quantum walk generated by a mixing operator $H_{\mathrm{M}}$:
\begin{equation}
\ket{\psi_p}
=
\prod_{l=1}^{p}
e^{-it_l H_{\mathrm{M}}}
e^{-i\gamma_l Q_C}
\ket{\psi_0},
\label{eq:qwoa_generic}
\end{equation}
where $Q_C$ is the cost operator, $\gamma_l$ is the phase parameter,
and $t_l$ is the walk time at layer $l$. The $2p$ parameters
$\{\gamma_l,t_l\}_{l=1}^{p}$ are optimized with respect to a
chosen objective function.

The choice of mixing operator in the protein folding problem determines how probability amplitude is redistributed among the encoded conformations. 

For conformational problems we use the integer mixer, which corresponds to a quantum walk on a Hamming graph. The integer mixer treats each pair of qubits as a four-level variable. For a register divided into two-qubit blocks, it is defined as
\begin{equation}
H_{\mathrm{int}}
=
\sum_{m=0}^{n_t/2-1}
\left(
X_{2m}
+
X_{2m+1}
+
X_{2m}X_{2m+1}
\right).
\label{eq:integer_mixer}
\end{equation}
Within each two-qubit block, the integer mixer allows each encoded turn direction to transition directly to any of the other three directions.

Non-variational QWOA (NVQWOA) reduces the number of optimized parameters by generating all layer-dependent angles from three global parameters \( \boldsymbol{\theta}=(\gamma,t,\beta).\) For $p>1$, we define
\begin{equation}
u_l=\frac{l-1}{p-1},
\qquad
l=1,\ldots,p.
\end{equation}
The layer-dependent parameters are then given by
\begin{equation}
\gamma_l
=
\gamma\left[\beta+(1-\beta)u_l\right],
\qquad
t_l
=
t\left[1-(1-\beta)u_l\right].
\label{eq:nvqwoa_schedule}
\end{equation}
This parameterization thus reduces the number of optimized parameters from \(2p\) to three, independent of the circuit depth. Once \((\gamma,t,\beta)\) are specified, the resulting schedules determine the layer-dependent parameters \(\{\gamma_l,t_l\}_{l=1}^{p}\) used to evolve the quantum state throughout the \(p\)-layer circuit.

\section{Two-stage quantum walk optimization framework}
\label{sec:framework}

\subsection{Motivation}
\label{sec:motivation}
Consider a constrained problem with cost $H(x)=E(x)+\lambda\,C(x)$, where $C(x)\geq 0$ and $\lambda$ is large enough that the minimizers of $H$ lie in feasible subspace $\mathcal{F}=\{x:C(x)=0\}$. The feasible subspace of this hard problem is then exactly the solution set of the easier problem of minimizing $C$ alone. A direct quantum optimization of $H$ ignores this structure: the uniform initial state places most of its probability outside $\mathcal{F}$ when $\mathcal{F}$ is a small fraction of the search space, and standard mixers such as the integer mixer of Eq.~\eqref{eq:integer_mixer} couple states without distinguishing feasible from infeasible ones.

We therefore solve the problem in two stages, whose ingredients are illustrated in Fig.~\ref{fig:motivation}. The uniform state (Fig.~\ref{fig:motivation}a) spreads its amplitude equally over feasible and infeasible solutions, wasting most of it outside $\mathcal{F}$. Stage~I instead solves the easier problem and prepares an anchor state $\ket{r}$ (Fig.~\ref{fig:motivation}b), whose amplitude is concentrated on $\mathcal{F}$. Stage~II starts from $\ket{r}$ and uses the anchor mixer $e^{-it\ket{r}\!\bra{r}}$ (Fig.~\ref{fig:motivation}c), a quantum walk on the graph with adjacency matrix $\ket{r}\!\bra{r}$. Since $\ket{r}$ is concentrated on $\mathcal{F}$, this graph strongly connects feasible solutions to each other and only weakly connects them to infeasible ones. As the cost phase is diagonal, probability can leave $\mathcal{F}$ only through these weak couplings, whose strength is set by the small infeasible component of $\ket{r}$. Stage~II therefore searches mainly within $\mathcal{F}$ and focuses its optimization on lowering $E$.

The SAW and PSP problems of Sec.~\ref{sec:background} form exactly such a pair, with SAW as the easier problem and PSP as the hard one. Both are defined on the same configuration register, and the PSP cost in Eq.~\eqref{eq:hpsp} contains the SAW cost as its penalty term, with a weight $\lambda_N$ that makes every overlapping conformation cost more than any self-avoiding one. The feasible set $\mathcal{F}$ shrinks from $42.19\%$ of the register at $N=6$ to $4.75\%$ at $N=13$ (Table~\ref{tab:feasible}). Because the SAW problem is sequence-independent, Stage~I is solved once per chain length and reused for every sequence of that length.

\begin{table}[!t]
\caption{Size of the configuration register and fraction of self-avoiding walks (first two turns fixed).}
\label{tab:feasible}
\centering
\setlength{\tabcolsep}{0pt}
\begin{tabular*}{\columnwidth}{@{\extracolsep{\fill}}cccc@{}}
\toprule
$N$ & Turn sequences $4^{N-3}$ & SAWs $|\mathcal{F}|$ & $|\mathcal{F}|/4^{N-3}$ \\
\midrule
6  & 64          & 27       & 42.19\% \\
7  & 256         & 79       & 30.86\% \\
8  & 1\,024      & 233      & 22.75\% \\
9  & 4\,096      & 683      & 16.67\% \\
10 & 16\,384     & 2\,005   & 12.24\% \\
11 & 65\,536     & 5\,849   & 8.92\% \\
12 & 262\,144    & 17\,107  & 6.53\% \\
13 & 1\,048\,576 & 49\,833  & 4.75\% \\
\bottomrule
\end{tabular*}
\end{table}

\begin{figure*}[!t]
\centering
\includegraphics[width=\textwidth]{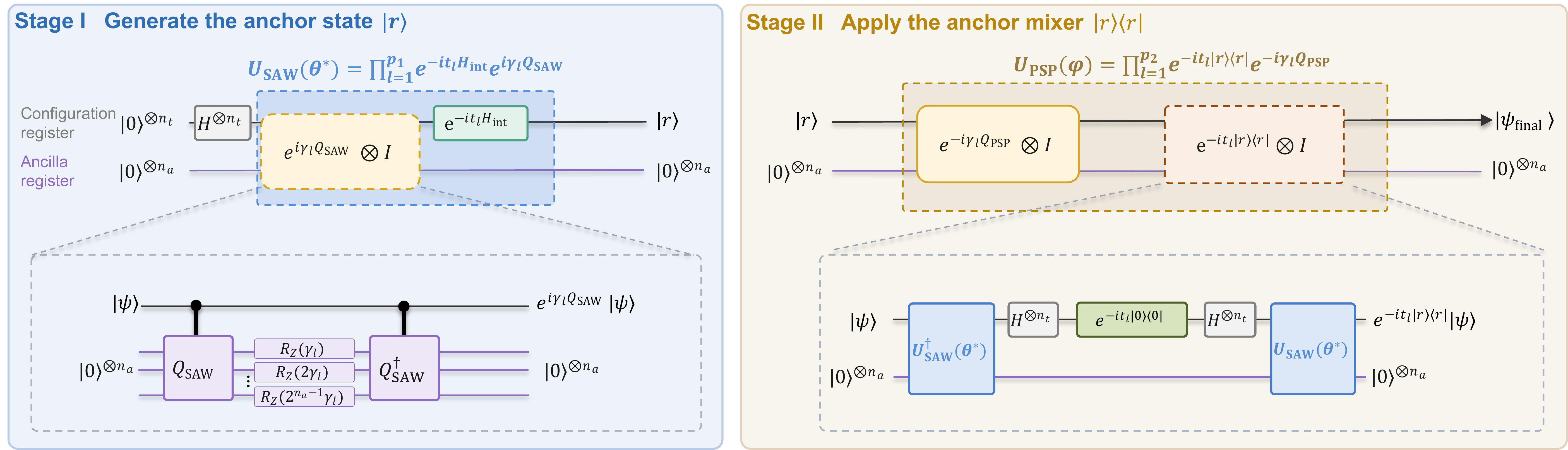}
\caption{Overview of the two-stage framework. Stage~I, generate the anchor state: NVQWOA acts on the configuration register of $n_t$ qubits, assisted by an ancilla register of $n_a$ qubits shared by both stages. After a layer of Hadamard gates, $U_{\mathrm{SAW}}(\theta^{*})$ applies $p_1$ layers, each consisting of the cost phase $e^{i\gamma_l Q_{\mathrm{SAW}}}$ followed by the quantum walk $e^{-it_l H_{\mathrm{int}}}$ with the integer mixer $H_{\mathrm{int}}$, and outputs the anchor state $\ket{r}$ with the ancilla register returned to $\ket{0}^{\otimes n_a}$. The lower box expands the cost phase: the overlap count $Q_{\mathrm{SAW}}(x)$ is computed into the ancilla register ($Q_{\mathrm{SAW}}$), the rotations $R_Z(2^k\gamma_l)$ imprint the phase, and the ancilla register is uncomputed ($Q_{\mathrm{SAW}}^{\dagger}$) \cite{haner2018optimizing,childs2017lecture}. The schedule parameters $\theta=(\gamma,t,\beta)$ are optimized from the favorable start by minimizing $\langle Q_{\mathrm{SAW}}\rangle_\theta$, which gives $\theta^{*}$. Stage~II, apply the anchor mixer: AQWOA starts from $\ket{r}$ and applies $p_2$ layers of $U_{\mathrm{PSP}}(\varphi)$, each consisting of the cost phase $e^{-i\gamma_l Q_{\mathrm{PSP}}}$, evaluated through the ancilla register, followed by the anchor mixer $e^{-it_l\ket{r}\!\bra{r}}$. The lower box shows that the anchor mixer acts on the configuration register and reuses the Stage~I circuit, while the ancilla register enters and leaves in $\ket{0}^{\otimes n_a}$. The parameters $\varphi=\{\gamma_l,t_l\}_{l=1}^{p_2}$ are optimized by minimizing $\mathrm{CVaR}_\alpha(Q_{\mathrm{PSP}})$ over the exact output distribution of the configuration register; measuring this register yields feasible, low-energy conformations.}

\label{fig:overview}
\end{figure*}

\begin{table}
    \centering
    \caption{Summary of the QWOA settings for each two stages of the framework. The final state (after optimization) of Stage I is the anchor state $\ket{r}$ which is also the initial state of Stage II.}
    \begin{tabular*}{\columnwidth}{@{\extracolsep{\fill}}ccc@{}}
    \toprule
         Setting & Stage I & Stage II\\
        \midrule
        Number of layers & $p_1$ & $p_2$\\
        Initial state & $\ket{+}^{\otimes n_t}$ & $\ket{r}$\\
        Cost Hamiltonian & $Q_{\mathrm{SAW}}$ & $Q_{\mathrm{PSP}}$\\
        Mixing Hamiltonian & $H_{\mathrm{int}}$ & $\ket{r}\bra{r}$\\
        Final state & $\ket{r}$ & $\ket{\psi_\mathrm{final}}$\\
        \bottomrule
    \end{tabular*}
    \label{tab:qwoa-settings}
\end{table}

\subsection{Overview}
\label{sec:overview}

The AQWOA framework decomposes into two stages, each an instance of QWOA (Fig.~\ref{fig:overview}). Stage I minimizes the number of overlaps to obtain feasible solutions while Stage II minimizes the conformational energy (with overlap penalization) to identify energetically favorable conformations, a step toward predicting biologically realistic folds. Table \ref{tab:qwoa-settings} summarizes the QWOA settings for both stages.

Stage~I addresses the sequence-independent SAW problem on the configuration register alone. Starting from a uniform superposition, NVQWOA applies a parameterized circuit $U_{\mathrm{SAW}}(\theta)$ consisting of $p_1$ layers. For this stage the mixing Hamiltonian is the Hamming graph $H_{\mathrm{int}}$ from Eq \ref{eq:integer_mixer} and the cost Hamiltonian is $Q_{\mathrm{SAW}}$ from Eq \ref{eq:hsaw}. The initial state is $\ket{+}^{\otimes n_t}$. 
The layer-wise parameters are determined by a three-parameter schedule $\theta=(\gamma,t,\beta)$. Starting from the parameter set $\theta^{(0)}$, these parameters are optimized by minimizing $\langle Q_{\mathrm{SAW}}\rangle$. The optimized circuit $U_{\mathrm{SAW}}(\theta^{*})$ prepares an anchor state $\ket{r}$ whose probability is concentrated on the feasible subspace $\mathcal{F}$.

Stage~II addresses the sequence-dependent PSP problem mainly on the configuration register, with the ancilla register used only to evaluate the cost phase, reusing the optimized circuit $U_{\mathrm{SAW}}(\theta^{*})$ from Stage~I for two purposes. First, the configuration register is initialized with the anchor state $\ket{r}$, providing a SAW-informed warm start for the PSP optimization. Second, it is used to construct the anchor mixer $e^{-it_{l}\ket{r}\!\bra{r}}$ to suppress the leakage of probability into infeasible conformations during optimization. Each of the $p_2$ layers applies the cost phase $e^{-i\gamma_l Q_{\mathrm{PSP}}}$, followed by the anchor mixer on the configuration register. The circuit parameters $\varphi=\{\gamma_l,t_{l}\}_{l=1}^{p_2}$ are optimized by minimizing the $\mathrm{CVaR}_\alpha$ objective associated with the Hamiltonian $Q_{\mathrm{PSP}}$. Finally, measurements of the optimized quantum state are used to identify feasible, low-energy protein conformations.

Algorithm~\ref{alg:framework} summarizes the complete framework. Stage~I is run once per chain length, and its output is reused for every sequence of that length. Because the Stage~I circuit $U_{\mathrm{SAW}}(\boldsymbol{\theta}^{*})$ both prepares the warm-start state and implements the anchor mixer of Stage~II, SAW preparation and protein folding are not two independent optimizations. They are coupled through a single anchor state, so that the geometric information obtained in Stage~I determines both where Stage~II starts and how it moves. The output is a set of measurement outcomes $(x)$. Each turn string $x$ is decoded into lattice coordinates through the turn indicators of Sec.~\ref{sec:encoding}, and the lowest-energy self-avoiding sample is reported as the predicted conformation.

\begin{figure}[tb]
\begin{minipage}{\columnwidth}
\begin{algorithm}[H]
\caption{Two-stage quantum walk optimization for protein structure prediction}
\label{alg:framework}
\textbf{Input:}\ amino-acid sequence of length $N$, depths $p_1,p_2$, CVaR level $\alpha$\\
\textbf{Output:} a turn bitstring $x$ encoding a low-energy self-avoiding conformation
\begin{algorithmic}[1]
\Statex \textbf{Stage I: Preparing the anchor state}
\State $\boldsymbol{\theta}^{(0)}\gets(1/\sqrt{p_1},\,1/\sqrt{p_1},\,0.15)$
\State $\ket{\Psi(\boldsymbol{\theta})}\gets U_{\mathrm{SAW}}(\boldsymbol{\theta})\ket{+}^{\otimes n_t}$
\State $\boldsymbol{\theta}^{*}\gets\operatorname{Optimize}\bigl[\bra{\Psi(\boldsymbol{\theta})}Q_{\mathrm{SAW}}\ket{\Psi(\boldsymbol{\theta})},\,\boldsymbol{\theta}^{(0)}\bigr]$
\State $\ket{r}\gets U_{\mathrm{SAW}}(\boldsymbol{\theta}^{*})\ket{+}^{\otimes n_t}$
\Statex \textbf{Stage II: AQWOA for protein structure prediction}
\State $Q_{\mathrm{PSP}}\gets Q_{\mathrm{MJ}}+\lambda_N Q_{\mathrm{SAW}}$
\State $\ket{\psi(\boldsymbol{\varphi})}\gets U_{\mathrm{PSP}}(\boldsymbol{\varphi})\ket{r}$
\State Initialize $\boldsymbol{\varphi}^{(0)}$ randomly
\State $\boldsymbol{\varphi}^{*}\gets\operatorname{Optimize}\bigl[\operatorname{CVaR}_{\alpha}(Q_{\mathrm{PSP}};\boldsymbol{\varphi}),\,\boldsymbol{\varphi}^{(0)}\bigr]$
\State Measure $\ket{\psi(\boldsymbol{\varphi}^{*})}$ in the computational basis
\State \Return the lowest-energy self-avoiding conformation among the samples
\end{algorithmic}
\end{algorithm}
\end{minipage}
\end{figure}

\subsection{Upper bound on the leakage}

The framework we propose is based on the idea of anchoring the QWOA algorithm of Stage II onto the feasible solutions. In order to achieve this, the QWOA of stage II starts in an initial state $\ket{r}$ whose amplitudes are concentrated on feasible solutions. Moreover, the anchor mixer $e^{-it\ket{r}\bra{r}}$ is used to limit the leakage of the amplitudes toward the infeasible solutions. It turns out that it is possible to give an upper bound of this leakage as a function of the number of layers $p_2$ and the quality of the anchor. The final probability of measuring an infeasible solution from the final state of Stage II can be upper bounded. Furthermore, this upper bound scales linearly with the quality of the anchor and quadratically with the number of layers. While this upper bound might not be tight in practice, this highlights the need of having a good quality anchor. This upper bound is detailed in Theorem \ref{th:ubound}.

\begin{theorem}[Leakage upper bound]
    \label{th:ubound}

    Let $\ket{r}$ be the anchor state calculated from Stage I and $\epsilon$ be the probability of measuring an infeasible conformation from state $\ket{r}$. Similarly, let $\ket{\psi_{\mathrm{final}}}$ be the final state calculated from Stage II and $\eta_{p_2}$ be the probability of measuring an infeasible conformation from it, where $p_2$ is the number of QWOA layers for Stage II. 
    The following upper bound holds:
    \begin{align*}
    \eta_{p_2} &\leq \epsilon \left(1+2\sum_{l=1}^{p_2}\left|\sin\frac{t_l}{2}\right| \left|\braket{r\mid\psi_{l}}\right| \right)^2\\
            &\leq \epsilon (2p_2+1)^2,
    \end{align*}
    where $\ket{\psi_l}$ is the state after $l$ layers.

    Note that the overlap $\left|\braket{r\mid\psi_{l}}\right|$ will decrease as $\ket{\psi_l}$ gets further away from the initial state $\ket{r}$ and closer from the objective of Stage II.
\end{theorem}
\begin{proof}
		\newcommand{\feas}{\Pi_{\mathcal{F}}}
		\newcommand{\nfeas}{\Pi_{\overline{\mathcal{F}}}}
		Let $\nfeas$ denote the projector onto the infeasible solutions. We recall that, for one layer $e^{-it_l\ket{r}\bra{r}}e^{-i\gamma_lQ_{\mathrm{PSP}}}$ of Stage II QWOA, only the mixing part may leak from the feasible to the non feasible solutions. The mixer can be written as 
		$$
		e^{-it_l\ket{r}\bra{r}} = I + (e^{-it}-1)\ket{r}\bra{r}.
		$$
		We note $\epsilon = \Vert\nfeas\ket{r}\Vert^2$ the probability of measuring a infeasible solution from the anchor state. Similarly, if $\ket{\psi_l}$ is the quantum state after $l$ layers of Stage II, then we define the probability of measuring a infeasible solution from that state  $\eta_l = \Vert\nfeas\ket{\psi_l}\Vert^2$.
		
		Using $e^{-it_l\ket{r}\bra{r}} = I + (e^{-it}-1)\ket{r}\bra{r}$ and $\left|e^{-it}-1\right| = 2\left|\sin\frac{t}{2}\right|$, one can derive for any $l>0$
		\begin{align*}
		\sqrt{\eta_l} &= \Vert\nfeas e^{-it_l\ket{r}\bra{r}}e^{-i\gamma_lQ_{\mathrm{PSP}}}\ket{\psi_{l-1}}\Vert\\
		&= \Vert\nfeas e^{-i\gamma_lQ_{\mathrm{PSP}}}\ket{\psi_{l-1}} +\\
		&\qquad (e^{-it_l}-1)\nfeas \ket{r}\bra{r}e^{-i\gamma_lQ_{\mathrm{PSP}}}\ket{\psi_{l-1}}\Vert\\
		&\leq \Vert\nfeas e^{-i\gamma_lQ_{\mathrm{PSP}}}\ket{\psi_{l-1}}\Vert +\\
		&\qquad 2\left|\sin\frac{t_l}{2}\right| \Vert \nfeas \ket{r}\bra{r}e^{-i\gamma_lQ_{\mathrm{PSP}}}\ket{\psi_{l-1}}\Vert\\
		&= \sqrt\eta_{l-1} + 2\left|\sin\frac{t_l}{2}\right| \left|\bra{r}e^{-i\gamma_lQ_{\mathrm{PSP}}}\ket{\psi_{l-1}}\right| \sqrt\epsilon\\
		&= \sqrt\eta_{l-1} + 2\left|\sin\frac{t_l}{2}\right| \left|\braket{r\mid\psi_{l}}\right| \sqrt\epsilon.\\
		\end{align*}
		
		Since $\eta_0 = \epsilon$, it holds that for any $l\geq 0$,
		$$
		\sqrt\eta_l \leq \sqrt\epsilon \left(1+2\sum_{k=1}^l\left|\sin\frac{t_k}{2}\right| \left|\braket{r\mid\psi_{k}}\right| \right),
		$$
		and
		\begin{align*}
		    \eta_l &\leq \epsilon \left(1+2\sum_{k=1}^l\left|\sin\frac{t_k}{2}\right| \left|\braket{r\mid\psi_{k}}\right| \right)^2\\
            &\leq \epsilon (2l+1)^2,
		\end{align*}

		which concludes the proof.
	\end{proof}

\section{Simulation results}
\label{sec:results}

The numerical experiments follow the two stages of the framework. We first assess how reliably the Stage~I circuit prepares the self-avoiding anchor state. We then use this state as a warm start with original mixers and track how its feasibility evolves under the Stage~II circuit. Finally, we evaluate the complete framework and use an ablation study to separate the contributions of the anchor state and the anchor mixer.

\begin{table}[!h]
\centering
\caption{Stage-II methods compared in this work. All methods use the same cost phase $e^{-i\gamma_lQ_{\mathrm{PSP}}}$ and differ only in the initial state and the mixer.}
\label{tab:methods}
\begin{tabular*}{\columnwidth}{@{\extracolsep{\fill}}lll@{}}
\toprule
Method & Initial state & Mixer \\
\midrule
Standard QWOA  & $\ket{+}^{\otimes n_t}$ & $H_{\mathrm{int}}$ \\
Anchor + Integer mixer   & $\ket{r}$               & $H_{\mathrm{int}}$ \\
Uniform + Anchor mixer   & $\ket{+}^{\otimes n_t}$ & $\ket{r}\!\bra{r}$ \\
AQWOA                    & $\ket{r}$               & $\ket{r}\!\bra{r}$ \\
\bottomrule
\end{tabular*}
\end{table}

\subsection{Simulation setup}
\label{sec:res_setup}

All experiments are conducted using exact statevector simulation, eliminating sampling noise from finite-shot measurements. 

\emph{Instances.} We generate 50 distinct amino-acid sequences for each chain length $N\in\{6,7,\ldots,11\}$ by drawing each residue uniformly from the 20 standard amino acids, yielding 300 instances. Because the first two turns are fixed, the configuration register holds $n_t=2(N-3)=6$, $8$, $10$, $12$, $14$ and $16$ qubits, respectively. The penalty weight $\lambda_N$ is the smallest integer that makes every overlapping conformation cost more than any self-avoiding one even when every contact takes the most negative Miyazawa--Jernigan energy, giving $\lambda_N=4$, $15$, $23$, $30$, $30$ and $37$ for $N=6$ to $11$.

\emph{Stage~I.} QWOA minimizes $\langle Q_{\mathrm{SAW}}\rangle$ with the integer mixer $H_{\mathrm{int}}$ at depth $p_1=20$. It starts from $(\gamma^{(0)},t^{(0)},\beta^{(0)})=(1/\sqrt{p_1},\,1/\sqrt{p_1},\,0.15)$ and is optimized with L-BFGS-B within $\gamma\in[0,2\pi]$, $t\in[0,\pi]$ and $\beta\in[0,1]$, with at most 500 iterations. The resulting anchor state $\ket{r}$ depends only on $N$, so it is prepared once per chain length and shared by all 50 sequences of that length.

\emph{Stage~II.} The Stage~II circuits are evaluated at depths $p_2\in\{5,10,20,30\}$, with $2p_2$ free parameters $\{\gamma_l,t_l\}_{l=1}^{p_2}$ in the domain $\gamma_l\in[-2\pi,2\pi]$, $t_l\in[0,\pi]$. The objective is $\mathrm{CVaR}_{0.25}$ of $Q_{\mathrm{PSP}}$ evaluated on the exact output distribution, and it is minimized with L-BFGS-B with at most 500 iterations. Initial parameters are drawn as $\gamma_l\sim U(-\pi,\pi)$ and $t_l\sim U(0,\pi)$. For a given sequence, all methods in Table~\ref{tab:methods} start from the same parameter vector and share the cost, the parameter domain and the iteration limit, so differences between methods arise only from the initial state and the mixer.

\emph{Benchmarked methods.} Table~\ref{tab:methods} lists the four compared methods. All of them act on the configuration register alone and differ only in the initial state, either the uniform superposition $\ket{+}^{\otimes n_t}$ or the anchor state $\ket{r}$, and in the mixer, either the integer mixer $H_{\mathrm{int}}$ or the anchor mixer $\ket{r}\bra{r}$. Standard QWOA, which combines the uniform state with the integer mixer, serves as the baseline. For example, Uniform~+~Anchor mixer starts from $\ket{+}^{\otimes n_t}$ but uses the anchor mixer built from the Stage~I anchor state $\ket{r}$, which separates the contribution of the mixer from that of the initial state.

\emph{Metrics.} Stage~I is evaluated by the feasible probability $P_{\mathcal{F}}$ of the configuration register. For Stage~II, let $p(x)$ denote the probability of measuring the basis state $\ket{x}$ in the final state. The main metric is the ground-state probability
\begin{equation}
P_{\mathrm{GS}}=\sum_{x\in X^{*}}p(x),
\end{equation}
where $X^{*}=\arg\min_{x}Q_{\mathrm{PSP}}(x)$ is the set of ground-state configurations. $P_{\mathrm{GS}}$ is thus the probability that the configuration register returns a minimum-energy structure. In addition, the feasible probability $P_{\mathcal{F}}$ is also reported in Stage~II to quantify how much probability each method retains on self-avoiding conformations. For each chain length $N$, all metrics are given as the mean $\pm$ standard deviation (SD) over the tested sequences.

\subsection{NVQWOA for SAW problems with longer sequences}
\label{sec:res_saw}

To examine whether NVQWOA with favorable start maintains its performance on the SAW problem as the chain grows, we consider chain lengths from $N=5$ to $N=13$, where $N=13$ corresponds to a configuration register of $20$ qubits. Since the SAW problem depends only on the chain length, a single run of NVQWOA per length prepares an anchor state that is shared by all sequences of that length. We use the integer mixer and vary the depth over $p_1\in\{5,10,20,40\}$, where $p_1=20$ is the setting used to prepare the anchor state for Stage~II.

\begin{figure}[h]
\centering
\includegraphics[width=\columnwidth]{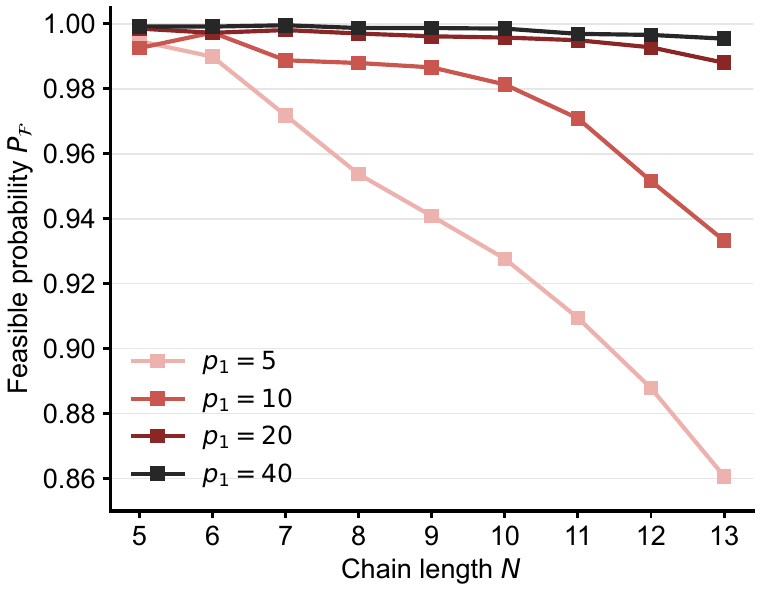}
\caption{Feasible probability $P_{\mathcal{F}}$ of NVQWOA with favorable start and the integer mixer for $N=5$--$13$ at Stage-I depths $p_1=5$, $10$, $20$ and $40$, which all exceed $86\%$ over the given lengths.}
\label{fig:res_saw}
\end{figure}

Fig.~\ref{fig:res_saw} shows that $P_{\mathcal{F}}$ increases with the depth $p_1$, and the gain is largest for the longest chains. At $N=13$, NVQWOA reaches $86.1\%$ at $p_1=5$, $93.3\%$ at $p_1=10$ and $98.8\%$ at $p_1=20$, and $p_1=20$ maintains $P_{\mathcal{F}}\geq98.8\%$ over all lengths. Doubling the depth to $p_1=40$ changes $P_{\mathcal{F}}$ by less than $0.3$ percentage points for $N\le11$ and raises it to $99.5\%$ at $N=13$. This trend indicates that, as the chain length increases, a high feasible probability can be maintained by increasing the circuit depth of NVQWOA, with a single run from the favorable start.

\begin{figure}[h]
\centering
\includegraphics[width=\columnwidth]{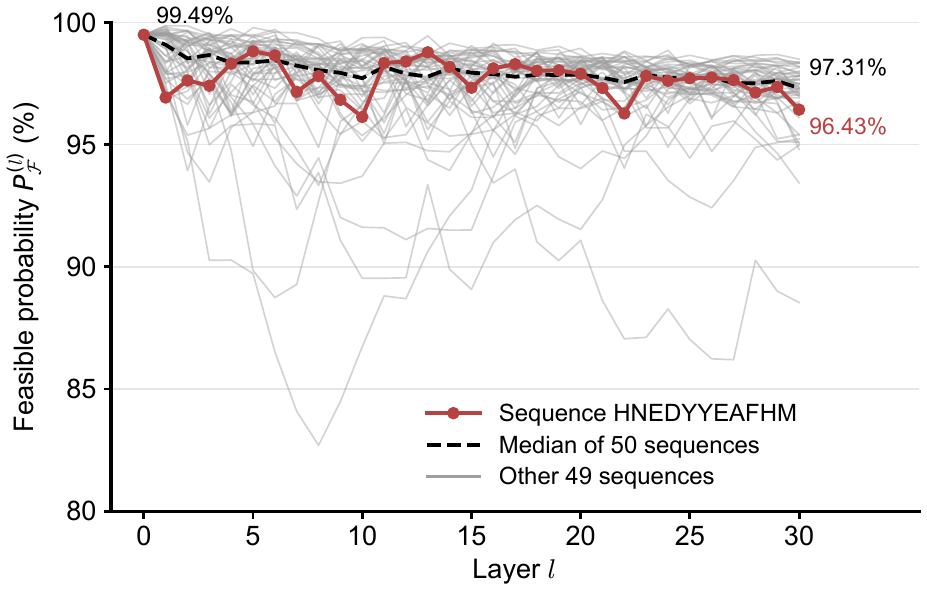}
\caption{
Feasible probability after $l$ layers of the optimized AQWOA circuits ($N=11$, $p_2=30$); $l=0$ is the anchor state with $P_{\mathcal{F}}^{(0)} = 99.49\%$. Red: a randomly selected sequence (HNEDYYEAFHM), ending at $96.43\%$; grey: the other 49 sequences; black dashed: the median, ending at $97.31\%$ (mean $96.91\%$, Table~\ref{tab:folding}).}
\label{fig:res_full}
\end{figure}

\subsection{Minimal leakage into infeasible conformations}
\label{sec:res_warm}

Once Stage~I has prepared an anchor state with a high total feasible probability, a key question is whether Stage~II preserves this feasibility while it minimizes $Q_{\mathrm{PSP}}$. To answer it, we apply the optimized AQWOA circuits for 50 sequences at $N=11$ and $p_2=30$, and record the feasible probability after every layer (Fig.~\ref{fig:res_full}). As shown, leakage into infeasible conformations remains minimal throughout the circuit. The median decreases only from $99.49\%$ in the anchor state to $97.31\%$ after 30 layers, a loss of about $2$ percentage points over the full circuit. Of the 50 sequences, 46 stay above $90\%$ at every layer; the remaining four dip to between $82.7\%$ and $89.1\%$ in intermediate layers, and three of them recover to about $97\%$ by the last layer. This retention is due to the anchor mixer; starting from the same anchor state, the integer mixer ends at a mean $P_{\mathcal{F}}$ of only $11.21\%$ at $N=11$ (Table~\ref{tab:folding}), close to the feasible fraction of the uniform state.

The small size of the leakage follows from the construction of the circuit, as formalized in Theorem \ref{th:ubound}.  The cost phase unitary $e^{-i\gamma_l Q_{\mathrm{PSP}}}$ is diagonal and leaves $P_{\mathcal{F}}$ unchanged. The change comes solely from the anchor mixer $e^{-it_l\ket{r}\!\bra{r}}$, which alters the state along $\ket{r}$. Each layer can therefore add to the infeasible part of the state only a multiple of the infeasible component of $\ket{r}$, whose weight is $1-P_{\mathcal{F}}(\ket{r})=0.51\%$. The contributions added at different layers carry different phases, set by the preceding cost phases and mixing times, so they interfere constructively in some layers and destructively in others, and $P_{\mathcal{F}}^{(l)}$ moves up and down. Because the infeasible component of $\ket{r}$ is small, the fluctuations remain limited, and feasibility is largely preserved throughout Stage~II.

\begin{table*}[t]
\centering
\caption{Stage-II comparison at $p_2=30$. Each entry gives the mean over the 50 sequences of each length in \%, with the standard deviation in parentheses. The best mean per column is in bold.}
\label{tab:folding}
\footnotesize\setlength{\tabcolsep}{3pt}
\begin{tabular*}{\textwidth}{@{\extracolsep{\fill}}ll cccccc@{}}
\toprule
 & Method & $N=6$ & $N=7$ & $N=8$ & $N=9$ & $N=10$ & $N=11$ \\
\midrule
\multirow{4}{*}{$P_{\mathcal{F}}$} & Standard QWOA & 53.76 {\scriptsize(7.28)} & 45.40 {\scriptsize(2.78)} & 38.03 {\scriptsize(3.03)} & 25.00 {\scriptsize(0.02)} & 17.64 {\scriptsize(0.18)} & 11.21 {\scriptsize(0.08)} \\
 & Anchor + Integer mixer & 55.49 {\scriptsize(7.18)} & 46.06 {\scriptsize(2.70)} & 38.07 {\scriptsize(3.70)} & 25.32 {\scriptsize(2.28)} & 17.61 {\scriptsize(0.21)} & 11.21 {\scriptsize(0.08)} \\
 & Uniform + Anchor mixer & 42.39 {\scriptsize(5.64)} & 30.96 {\scriptsize(0.98)} & 31.87 {\scriptsize(1.76)} & 23.96 {\scriptsize(0.61)} & 17.33 {\scriptsize(0.40)} & 12.97 {\scriptsize(0.31)} \\
 & \textbf{AQWOA} & \textbf{91.13} {\scriptsize(9.48)} & \textbf{94.54} {\scriptsize(5.21)} & \textbf{94.73} {\scriptsize(3.30)} & \textbf{96.24} {\scriptsize(2.76)} & \textbf{96.91} {\scriptsize(1.55)} & \textbf{96.91} {\scriptsize(1.65)} \\
\midrule
\multirow{4}{*}{$P_{\mathrm{GS}}$} & Standard QWOA & 30.77 {\scriptsize(4.66)} & 25.14 {\scriptsize(3.47)} & 15.49 {\scriptsize(5.56)} & 0.49 {\scriptsize(0.83)} & 0.04 {\scriptsize(0.03)} & 0.02 {\scriptsize(0.01)} \\
 & Anchor + Integer mixer & 32.59 {\scriptsize(5.19)} & 25.22 {\scriptsize(3.22)} & 15.43 {\scriptsize(5.82)} & 0.53 {\scriptsize(0.99)} & 0.05 {\scriptsize(0.03)} & 0.02 {\scriptsize(0.01)} \\
 & Uniform + Anchor mixer & 33.30 {\scriptsize(4.72)} & 25.94 {\scriptsize(2.19)} & 23.88 {\scriptsize(4.76)} & 1.83 {\scriptsize(4.98)} & 0.18 {\scriptsize(0.24)} & 0.09 {\scriptsize(0.10)} \\
 & \textbf{AQWOA} & \textbf{55.84} {\scriptsize(20.27)} & \textbf{48.65} {\scriptsize(17.05)} & \textbf{35.66} {\scriptsize(9.40)} & \textbf{21.84} {\scriptsize(10.40)} & \textbf{21.63} {\scriptsize(6.90)} & \textbf{17.54} {\scriptsize(8.75)} \\
\bottomrule
\end{tabular*}
\end{table*}

\subsection{Performance of the complete two-stage framework}
\label{sec:res_folding}

To evaluate the complete framework and separate the contributions of its two components, we use a $2\times2$ design that crosses the initial state (uniform or anchor) with the mixer (integer or anchor), taking Standard QWOA as the baseline (Table~\ref{tab:methods}). Relative to this baseline, Anchor~+~Integer mixer changes only the initial state, Uniform~+~Anchor mixer changes only the mixer, and AQWOA, our proposed framework, changes both.

Across all chain lengths, AQWOA attains the highest mean $P_{\mathcal{F}}$ and $P_{\mathrm{GS}}$ among the four methods, as summarized in Table~\ref{tab:folding} for $p_2=30$. Its mean $P_{\mathcal{F}}$ stays between $91\%$ and $97\%$, whereas the other three methods end between $11\%$ and $56\%$. The advantage in $P_{\mathrm{GS}}$ widens as feasible conformations become scarcer. At $N=6$, AQWOA reaches $55.84\%$ against $30.77\%$ for Standard QWOA, a factor of about $1.8$. At $N=9$ the factor grows to about $45$, and at $N=11$ AQWOA still reaches $17.54\%$ while Standard QWOA falls to $0.02\%$. AQWOA exceeds Standard QWOA on $44$, $49$, $50$, $48$, $50$ and $50$ of the 50 sequences for $N=6$ to $11$, so the gain is not driven by a few favorable instances.

\begin{figure*}[!t]
\centering
\includegraphics[width=\textwidth]{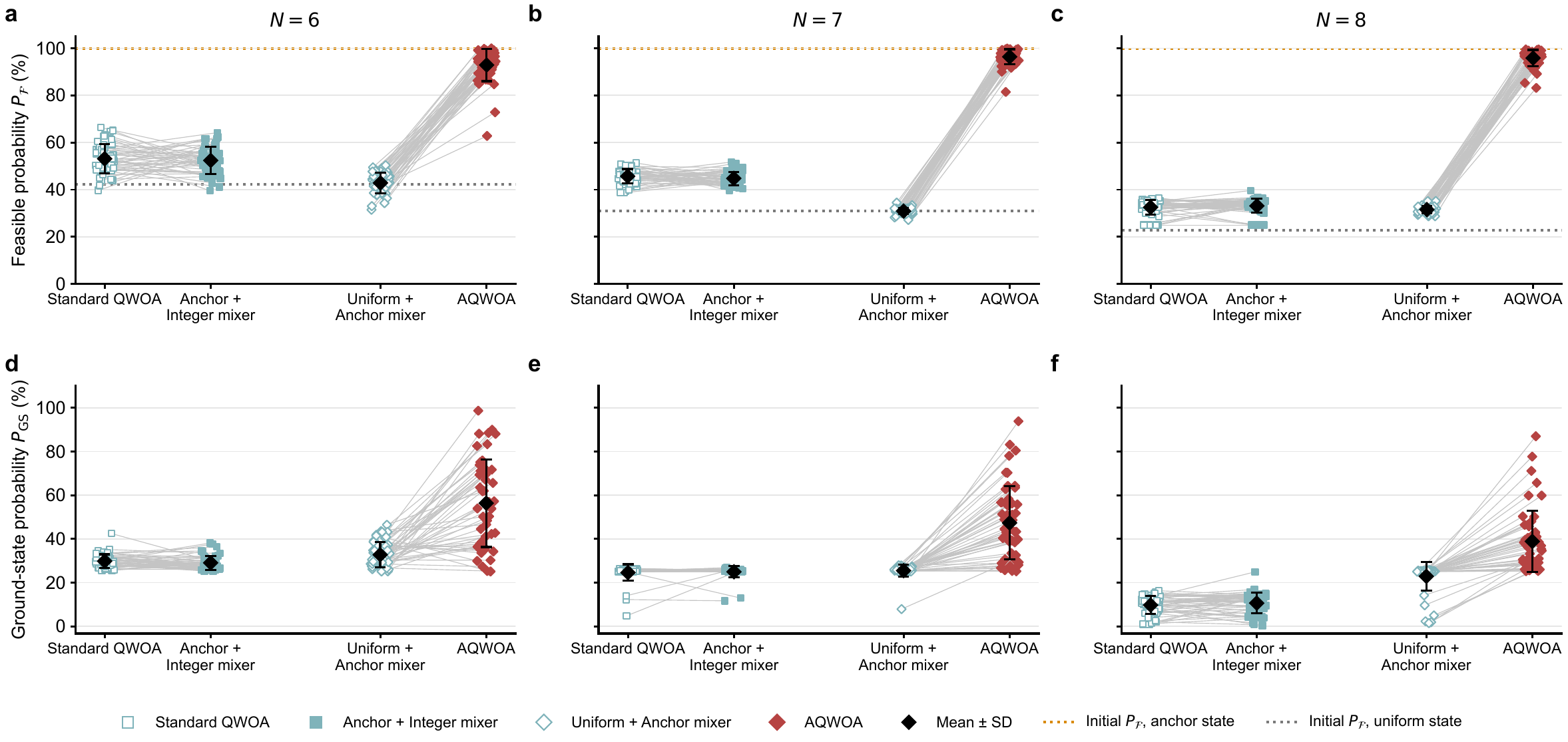}
\caption{Ablation of the initial state and the mixer at $p_2=20$ for $N=6$, $7$ and $8$ (50 sequences each). The four methods form a $2\times2$ design: Standard QWOA (baseline), Anchor + Integer mixer (anchor state alone), Uniform + Anchor mixer (anchor mixer alone) and AQWOA (both). (a)--(c)~Final feasible probability $P_{\mathcal{F}}$; dotted lines mark the initial $P_{\mathcal{F}}$ of the anchor state (orange) and of the uniform state (grey). (d)--(f)~Ground-state probability $P_{\mathrm{GS}}$. AQWOA is shown in red and the other three methods in teal; squares denote the integer mixer and diamonds the anchor mixer, and open and filled markers denote the uniform and anchor initial states, respectively. Each marker is one sequence, and grey lines connect the same sequence under the two initial states with the same mixer. Black diamonds with error bars give the mean $\pm$ SD.}
\label{fig:ablation}
\end{figure*}

\begin{figure*}[!t]
\centering
\includegraphics[width=\textwidth]{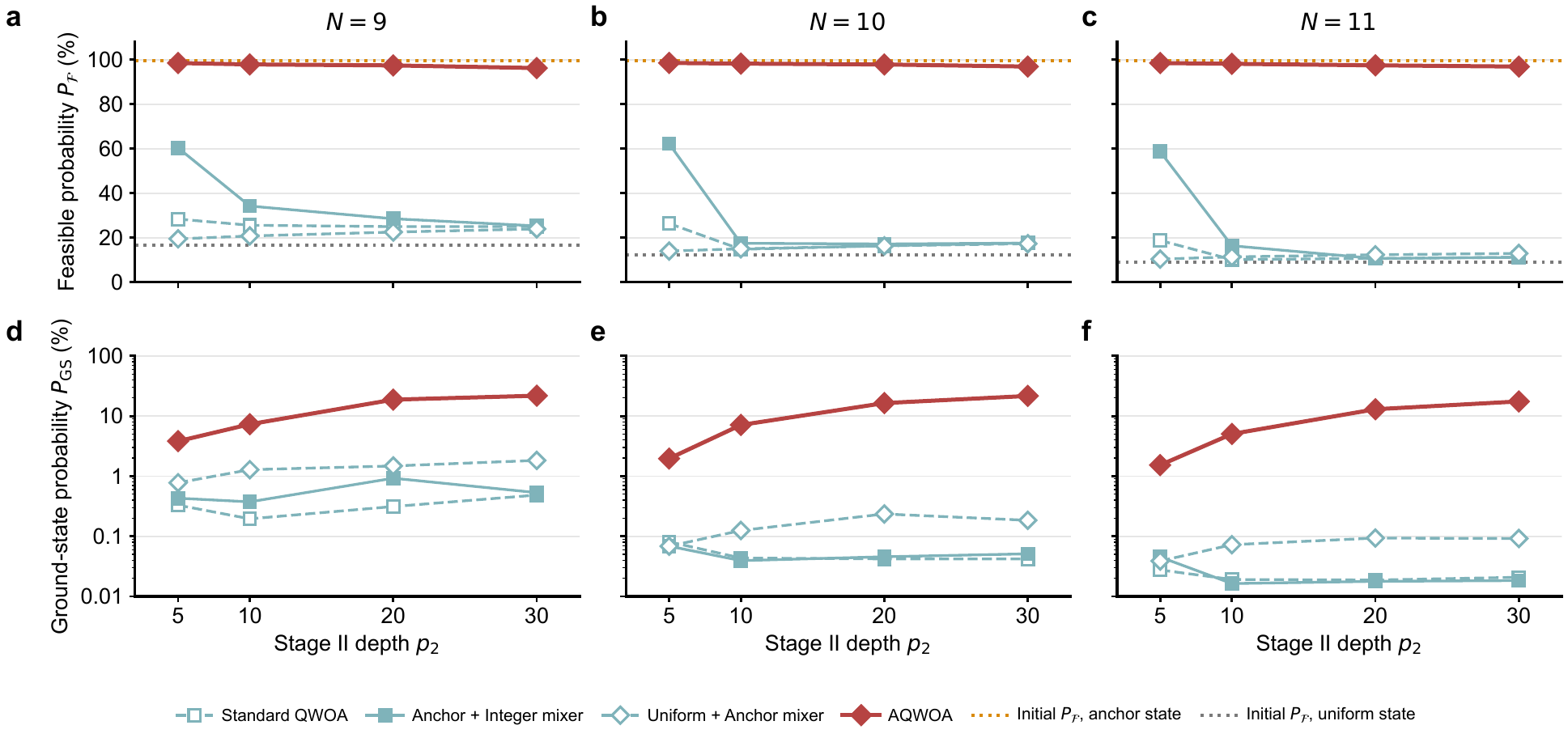}
\caption{Dependence on the Stage-II depth $p_2\in\{5,10,20,30\}$ for $N=9$, $10$ and $11$. (a)--(c)~Final feasible probability $P_{\mathcal{F}}$; dotted lines mark the initial $P_{\mathcal{F}}$ of the anchor state (orange) and of the uniform state (grey). (d)--(f)~Ground-state probability $P_{\mathrm{GS}}$ on a logarithmic scale. AQWOA is shown in red and the other three methods in teal; squares denote the integer mixer and diamonds the anchor mixer, and open markers with dashed lines denote the uniform initial state and filled markers with solid lines the anchor initial state. Each point is the mean over the 50 sequences of each length.}
\label{fig:depth}
\end{figure*}

The ablation in Fig.~\ref{fig:ablation} ($N=6$--$8$, $p_2=20$) shows that neither component alone reproduces this gain. The anchor state alone leaves both metrics essentially unchanged. The anchor mixer alone raises the mean $P_{\mathrm{GS}}$ at $N=8$ to $22.8\%$, more than twice that of Standard QWOA, but barely improves feasibility, ending at $P_{\mathcal{F}}$ of $43\%$, $31\%$ and $32\%$ for $N=6$, $7$ and $8$. This follows from the rank-one form of the anchor mixer, which acts only on the component of the state along $\ket{r}$ and leaves the orthogonal part unchanged. Because $\ket{r}$ is concentrated on $\mathcal{F}$, the uniform state has only a small overlap with it, so most of its amplitude lies outside the reach of the mixer. Starting from $\ket{r}$ instead places the entire state within this reach, and AQWOA reaches $38.8\%$ at $N=8$ while keeping $P_{\mathcal{F}}$ at $95.8\%$. The two components are therefore effective only when used together.

To examine whether these gains persist for longer chains and deeper circuits, we vary the Stage-II depth for $N=9$, $10$ and $11$ (Fig.~\ref{fig:depth}). AQWOA is the only method that benefits substantially from additional layers: at $N=11$, its mean $P_{\mathrm{GS}}$ increases from $1.5\%$ at $p_2=5$ to $5.0\%$, $13.0\%$ and $17.5\%$ at $p_2=10$, $20$ and $30$, while its $P_{\mathcal{F}}$ remains above $96\%$ at all depths. The other three methods stay below $2\%$ for $N=9$ and below $0.3\%$ for $N=10$ and $11$ at every depth. The $P_{\mathcal{F}}$ of Anchor~+~Integer mixer is about $60\%$ at $p_2=5$ but falls to the level of the uniform-start methods once $p_2\geq10$ for $N=10$ and $11$, which confirms the feasibility leakage of the integer mixer.

Overall, the two components are complementary: the anchor state provides a highly feasible starting point, and the anchor mixer confines the evolution close to the feasible subspace. In combination, they sustain a high $P_{\mathcal{F}}$, allowing additional layers to translate into a higher ground-state probability.

\section{Conclusion}
\label{sec:conclusion}

In this paper, we tackle the protein folding problem on the tetrahedral lattice, where the fraction of turn configurations that encode self-avoiding chains decreases rapidly with chain length. Most of the search space therefore consists of infeasible structures, which makes the ground state increasingly hard to find. To tackle this difficulty, we proposed a two-stage quantum walk optimization framework that splits the problem into two easier parts: geometric feasibility and energy minimization. In the first stage, NVQWOA with the favorable start solves the SAW problem with a single deterministic optimization, reaching a feasible probability of at least $98.8\%$ for $N=5$--$13$, whereas for $N\geq10$ about three quarters of randomly initialized runs end within $2$ percentage points of the uniform-superposition level. In the second stage, the resulting state serves both as the initial state and as the reference of an anchor mixer, a novel mixer that keeps the search largely within the feasible solution space by confining the mixing to the direction of the anchor state, so that its leakage into infeasible conformations is controlled by the residual infeasible probability of the Stage~I state. In exact simulations of 300 sequences with $N=6$ to $11$ at Stage-II depth $p_2=30$, the framework kept the mean feasible probability above $91\%$ and raised the mean ground-state probability at $N=11$ from $0.02\%$ for the standard QWOA baseline to $17.5\%$, an increase of nearly three orders of magnitude that neither the anchor state nor the anchor mixer achieved alone.

Because the anchor state does not depend on the amino-acid sequence, Stage~I is solved once per chain length and reused for every sequence of that length. More broadly, using an approximately feasible quantum state as the reference of the mixer offers a general way to construct novel mixers that keep the search within feasible solutions for constrained problems, particularly those whose feasible set is hard to enumerate. This benefit comes at the cost of circuit depth and gate count, since each anchor mixer layer requires the Stage~I circuit and its inverse. Future work will therefore investigate how to balance this circuit cost against solution quality, and whether more efficient quantum algorithms for the Stage~II PSP optimization could further raise the ground-state probability.

Beyond its algorithmic contribution, this work provides a foundation for extending quantum optimization to increasingly realistic models of protein folding. The simplified tetrahedral lattice model and short peptide sequences considered here allow the optimization performance of AQWOA to be assessed independently of the complexity of more detailed molecular representations. The substantial improvements observed in identifying low-energy conformations encourage further investigation of longer peptide chains, richer residue-residue interaction potentials, and additional physicochemical constraints. Ultimately, validation against experimentally determined structures will help establish whether, and to what extent, these algorithmic advances improve protein structure prediction. 

\begin{acknowledgments}
K.X. acknowledges support from a PhD grant from the Region Reunion and European Union (FEDER INTERREG 2021/2027) 20241218, 353561, and from the University of Western Australia for providing a Scholarship for International Research Fees (SIRF). M.R. is grateful to the European Union and the Region Reunion, France (POE FEDER 2021–2027, n°2025-0491-007178) for the funding support. PEACCEL is supported through a research program partially cofunded by the European Union (UE) and Region Reunion (FEDER). This work was also supported by the Australian Government through its Critical Technologies Challenge Program (CTCD000015). 
\end{acknowledgments}

\section*{Code availability}
The main numerical results and the code used to generate them are available at \href{https://github.com/Condi555/TwoStage-QWOA-PSP.git}{\texttt{TwoStage-QWOA-PSP}}\footnote{\url{https://github.com/Condi555/TwoStage-QWOA-PSP}}.

\bibliography{ref}

\appendix

\section{Heuristic initial parameters for Stage I}\label{sec:stageI}
In this appendix, we detail the specific scheduling and initial heuristic values of the circuit parameters used in Stage I. 

\subsection{NVQWOA formulation for the SAW problem}
\label{sec:nvqwoa_saw}

We apply NVQWOA to the sequence-independent SAW problem. The overlap Hamiltonian $Q_{\mathrm{SAW}}$ serves as the cost Hamiltonian, while the mixing operator $H_{\mathrm{int}}$ is chosen as the integer mixer. The configuration register is initialized in the uniform superposition
\begin{equation}
\ket{s}
=
\ket{+}^{\otimes n_t}.
\label{eq:saw_initial_state}
\end{equation}

For a circuit of depth $p_1$, the NVQWOA evolution is given by
\begin{equation}
\ket{\psi(\boldsymbol{\theta})}
=
\prod_{l=1}^{p_1}
e^{-it_l H_{\mathrm{int}}}
e^{+i\gamma_l Q_{\mathrm{SAW}}}
\ket{s},
\label{eq:saw_state}
\end{equation}
where $\ket{\psi(\boldsymbol{\theta})}$ denotes the final state prepared by the circuit. Since $Q_{\mathrm{SAW}}$ has integer eigenvalues, $e^{+i\gamma_l Q_{\mathrm{SAW}}}=e^{-i(2\pi-\gamma_l)Q_{\mathrm{SAW}}}$, so for $\gamma_l\in[0,2\pi]$ it is equivalent to the negative sign used in Eq.~\eqref{eq:qwoa_generic}; we adopt it so that the favorable start lies at small positive $\gamma$. The layer-dependent parameters are generated from the three global parameters \(\boldsymbol{\theta}=(\gamma,t,\beta)\) according to the NVQWOA schedule in Eq.~\eqref{eq:nvqwoa_schedule}.  The global parameters are optimized by minimizing the expected overlap cost:
\begin{equation}
\boldsymbol{\theta}^{*}
=
\underset{\boldsymbol{\theta}\in\mathcal{B}_1}{\operatorname{arg\,min}}\;
\langle\psi(\boldsymbol{\theta})|
Q_{\mathrm{SAW}}
|\psi(\boldsymbol{\theta})\rangle,
\label{eq:saw_optimization}
\end{equation}
where \(\mathcal{B}_1=[0,2\pi]\times[0,\pi]\times[0,1]\) defines the optimization domain for $(\gamma,t,\beta)$.

\begin{figure}[H]
\centering
\includegraphics[width=0.6\columnwidth]{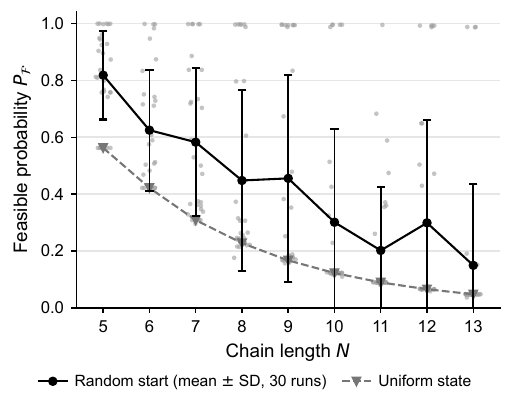}
\caption{Final feasible probability of NVQWOA from random initial parameters for $N=5$--$13$ (integer mixer, $p_1=20$). Grey dots: 30 runs per length with $\boldsymbol{\theta}^{(0)}$ drawn uniformly from $\mathcal{B}_1$; black circles: their mean $\pm$ SD. Dashed line: feasible fraction of the uniform state.}
\label{fig:random_start}
\end{figure}

\subsection{Motivation for the favorable start}
\label{sec:anchor_motivation}
Although NVQWOA reduces the number of optimized parameters to three, its performance on the SAW problem remains sensitive to parameter initialization at finite circuit depths. As a result, different random initializations may converge to substantially different feasible probabilities. 

This sensitivity is shown in Fig.~\ref{fig:random_start}, where for each chain length $N=5$--$13$ NVQWOA with the integer mixer at $p_1=20$ is run from 30 initial points $\boldsymbol{\theta}^{(0)}$ drawn uniformly from $\mathcal{B}_1$. The outcome varies strongly between runs: a few runs reach $P_{\mathcal{F}}\approx1$, whereas the typical run approaches the feasible fraction of the uniform state as the chain grows. The median final $P_{\mathcal{F}}$ exceeds this fraction by $26$ percentage points at $N=5$, by less than $3.5$ percentage points for $N\geq8$, and by less than $0.2$ percentage points for $N\geq10$, so most runs gain almost nothing over the initial uniform superposition.

To investigate this sensitivity, we performed independent NVQWOA optimizations, each initialized with parameters drawn uniformly at random from $\mathcal{B}_1$ on SAW instances with $N\in\{6,7,8\}$, using twelve circuit depths \(p_1\in\{2,3,4,5,6,8,10,12,15,20,25,30\},\) and both the binary and integer mixers, with 30 starts per setting. To compare the locations of the initial and optimized parameters across different circuit depths, we introduce the scaled coordinates \begin{equation}
a=\gamma^{(0)}\sqrt{p_1},
\qquad
b=t^{(0)}\sqrt{p_1},
\label{eq:scaled_anchor_coordinates}
\end{equation}
where $(\gamma^{(0)},t^{(0)})$ denotes the favorable start of the optimization. Once the region of $(a,b)$ from which the optimization reaches a high feasible probability has been identified, the initial values for a circuit of depth $p_1$ follow directly as $\gamma^{(0)}=a/\sqrt{p_1}$ and $t^{(0)}=b/\sqrt{p_1}$.

\begin{figure*}[!t]
\centering
\includegraphics[width=\textwidth]{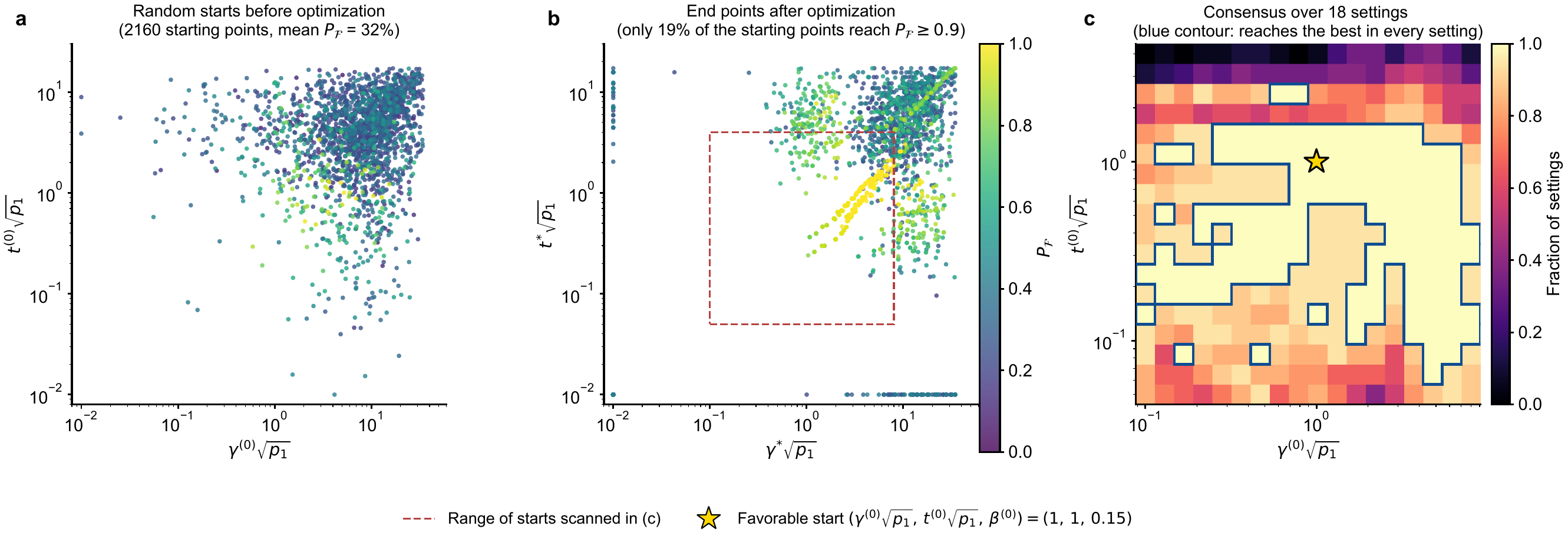}
\caption{Landscape of NVQWOA for the SAW problem
and selection of the favorable start ($N=6$--$8$). (a)~2160 random starts drawn uniformly from $\gamma\in[0,2\pi]$, $t\in[0,\pi]$ and $\beta\in[0,1]$ (12 circuit depths \(p_1\) spanning 2-30, both mixers, 30 starts per setting), coloured by the feasible probability $P_{\mathcal{F}}$ before optimization. (b)~Endpoints after optimization, coloured by the final $P_{\mathcal{F}}$; the dashed box marks the range of starting points scanned in (c), $a\in[0.1,8]$ and $b\in[0.05,4]$. (c)~Fraction of the 18 experimental settings ($N\in\{6,7,8\}$, $p_1\in\{5,10,20\}$, two mixers) in which a start on the $18\times18$ logarithmic grid with $\beta^{(0)}=0.15$ reaches the best $P_{\mathcal{F}}$ of the setting within $0.01$; the blue contour encloses the starts that succeed in every setting. The star marks the favorable start $(a,b,\beta^{(0)})=(1,1,0.15)$.}
\label{fig:anchor_landscape}
\end{figure*}

Three key observations can be drawn from Fig.~\ref{fig:anchor_landscape}. First, random initialization provides essentially no improvement before optimization. The mean feasible probability $P_{\mathcal{F}}$ is $31.7\%$ for randomly initialized parameters, compared with $31.9\%$ for the uniform superposition without any circuit evolution (Fig.~\ref{fig:anchor_landscape}a). Second, random initialization frequently leads the optimizer to poor local optima. Among all optimization runs, only $19\%$ achieve $P_{\mathcal{F}}\geq 0.9$, with many optimized parameter sets remaining in regions of relatively large parameter values (Fig.~\ref{fig:anchor_landscape}b). Third, the high-quality optima are concentrated in a relatively narrow region at small scaled angles, whereas the poor optima are scattered over the rest of the domain (Fig.~\ref{fig:anchor_landscape}b). Random initializations that start within this region are substantially more likely to converge to solutions with high feasible probability, indicating that the optimization outcome is strongly influenced by the initial basin. The dashed box in Fig.~\ref{fig:anchor_landscape}b marks the range of starting points scanned in the next step, which is chosen to cover this region.

\subsection{NVQWOA with the favorable start}
\label{sec:anchor_nvqwoa}
The above results indicate that the initialization of NVQWOA plays an important role in solving the SAW problem. We therefore equip NVQWOA with the favorable start, in which a fixed initialization point is selected from the identified favorable region of the parameter space, aiming to achieve consistent performance across small instances and potentially generalize to longer sequences. To identify a robust starting point, we further examine the basin of attraction over 18 experimental settings, consisting of $N\in\{6,7,8\}$, $p_1\in\{5,10,20\}$, and both the binary and integer mixers. The starting points are sampled on an $18\times18$ logarithmic grid over the scaled coordinates \(a\in[0.1,8],b\in[0.05,4],\) as shown in Fig.~\ref{fig:anchor_landscape}c. We set $\beta^{(0)}=0.15$ to focus the initialization search on $\gamma$ and $t$, while preserving substantial layer-wise variation in the evolution angles.

For each experimental setting, the best $P_{\mathcal{F}}$ is defined as the maximum value obtained from either the grid search or the random-initialization experiments. A grid point is regarded as successful if its optimized feasible probability is within $0.01$ of the best $P_{\mathcal{F}}$ for the corresponding experimental setting. Fig.~\ref{fig:anchor_landscape}c shows, for each grid point, the fraction of the 18 settings in which this criterion is satisfied; brighter regions therefore indicate initializations that are more robust across the settings. We select $(a,b)=(1,1)$ because it lies in a locally robust region, with all eight neighboring grid points satisfying the success criterion across all settings.

For a circuit of depth $p_1$, the selected favorable start parameters correspond to the deterministic initialization
\begin{equation}
\boldsymbol{\theta}^{(0)}
=
\left(
\frac{1}{\sqrt{p_1}},
\frac{1}{\sqrt{p_1}},
0.15
\right).
\label{eq:anchor}
\end{equation}
NVQWOA with the favorable start then consists of a single run of the optimization~\eqref{eq:saw_optimization} initialized at $\boldsymbol{\theta}^{(0)}$, without random restarts. Stage~I finally outputs the anchor state $|r\rangle$ and its preparation circuit,
\begin{equation}
		\newcommand{\nfeas}{\Pi_{\overline{\mathcal{F}}}}
\ket{r}
=
U_{\mathrm{SAW}}(\boldsymbol{\theta}^{*})\ket{s},
\quad
\epsilon
=
\bra{r}\nfeas\ket{r}
=
1-P_{\mathcal{F}}(\boldsymbol{\theta}^{*}),
\label{eq:saw_reference_state}
\end{equation}
where $\epsilon$ denotes the residual infeasible probability of $\ket{r}$. The state $\ket{r}$ and its preparation circuit $U_{\mathrm{SAW}}(\boldsymbol{\theta}^{*})$ are subsequently used to construct the warm-start initialization and the anchor mixer in Stage~II. Since the SAW problem depends only on the chain length $N$, Stage~I is performed once per chain length, and its outputs are reused for all sequences of that length.

\end{document}